\ifdefined\XeTeXversion\else\pdfoutput=1\fi
\documentclass{article}
\usepackage{iclr2027_conference,times}
\usepackage{iftex}
\ifXeTeX
  \DeclareFontFamily{TU}{ptm}{}
  \DeclareFontShape{TU}{ptm}{m}{n}{<-> "Times\space New\space Roman/OT:mapping=tex-text"}{}
  \DeclareFontShape{TU}{ptm}{m}{it}{<-> "Times\space New\space Roman/I/OT:mapping=tex-text"}{}
  \DeclareFontShape{TU}{ptm}{b}{n}{<-> "Times\space New\space Roman/B/OT:mapping=tex-text"}{}
  \DeclareFontShape{TU}{ptm}{b}{it}{<-> "Times\space New\space Roman/BI/OT:mapping=tex-text"}{}
  \DeclareFontShape{TU}{ptm}{m}{sc}{<-> "Times\space New\space Roman/OT:mapping=tex-text"}{}
  \DeclareFontFamily{TU}{pcr}{}
  \DeclareFontShape{TU}{pcr}{m}{n}{<-> "Courier\space New/OT"}{}
\fi

\usepackage{amsmath}
\usepackage{amssymb}
\usepackage{booktabs}
\usepackage{array}
\usepackage{graphicx}
\usepackage{tikz}
\usetikzlibrary{arrows.meta, positioning}

\newcommand{\NTest}{900}

\newcommand{\CsrHybrid}{0.753}
\newcommand{\CsrEndToEnd}{0.429}
\newcommand{\CsrGoldSpecLLM}{0.572}

\newcommand{\CsrMiniHybrid}{0.569}
\newcommand{\CsrMiniEndToEnd}{0.258}
\newcommand{\CsrMiniGoldSpecLLM}{0.383}
\newcommand{\CsrSolHybrid}{0.812}
\newcommand{\CsrSolEndToEnd}{0.874}
\newcommand{\CsrSolGoldSpecLLM}{1.000}

\newcommand{\Speccorrect}{0.636}
\newcommand{\SpecEquiv}{0.509}

\newcommand{\SpecMinicorrect}{0.327}
\newcommand{\SpecMiniEquiv}{0.299}

\newcommand{\SpecSolcorrect}{0.781}
\newcommand{\SpecSolEquiv}{0.713}

\newcommand{\CalibSearchMatched}{0.268}

\newcommand{\AttrGround}{0.279}

\newcommand{\AttrBuildGivencorrect}{0.446}

\newcommand{\AttrMiniGround}{0.539}

\newcommand{\AttrMiniBuildGivencorrect}{0.602}

\newcommand{\AttrSolGround}{0.126}

\newcommand{\AttrSolBuildGivencorrect}{0.000}

\newcommand{\SpecEndcorrect}{0.656}
\newcommand{\SpecEndEquiv}{0.511}
\newcommand{\SpecMiniEndcorrect}{0.338}
\newcommand{\SpecMiniEndEquiv}{0.302}
\newcommand{\SpecSolEndcorrect}{0.777}
\newcommand{\SpecSolEndEquiv}{0.706}
\newcommand{\SelfCheckRate}{0.753}
\newcommand{\SelfCheckAgree}{900}
\newcommand{\SelfCheckTotal}{900}

\newcommand{\CompatFuture}{0.718}
\newcommand{\ValidUnobserved}{0.426}

\newcommand{\HandoffSolcorrectDirect}{1.000}

\newcommand{\HandoffMinicorrectDirect}{0.398}

\newcommand{\CsrQwenHybrid}{0.704}
\newcommand{\CsrQwenEndToEnd}{0.503}
\newcommand{\CsrQwenGoldSpecLLM}{0.677}

\newcommand{\SpecQwencorrect}{0.607}
\newcommand{\SpecQwenEquiv}{0.530}
\newcommand{\SpecQwenEndcorrect}{0.593}
\newcommand{\SpecQwenEndEquiv}{0.531}

\newcommand{\AttrQwenGround}{0.322}

\newcommand{\AttrQwenBuildGivencorrect}{0.294}

\newcommand{\CsrGemmaHybrid}{0.791}
\newcommand{\CsrGemmaEndToEnd}{0.792}
\newcommand{\CsrGemmaGoldSpecLLM}{0.976}

\newcommand{\SpecGemmacorrect}{0.718}
\newcommand{\SpecGemmaEquiv}{0.650}
\newcommand{\SpecGemmaEndcorrect}{0.709}
\newcommand{\SpecGemmaEndEquiv}{0.639}

\newcommand{\AttrGemmaGround}{0.200}

\newcommand{\AttrGemmaBuildGivencorrect}{0.011}

\newcommand{\ProbeBudgetSearch}{0.033}

\newcommand{\ProbeTasks}{60}

\newcommand{\ProbeDensityOrders}{3.6}

\newcommand{\StrictMaxShift}{0.022}
\newcommand{\AmbigAllUncorrect}{86}

\newcommand{\AmbigConsensus}{27}

\newcommand{\AmbigNullMean}{6.0}
\newcommand{\AmbigNullLo}{2}
\newcommand{\AmbigNullHi}{10}

\newcommand{\AmbigThreshold}{4}

\newcommand{\AmbigAmzConsensus}{15}

\usepackage{hyperref}
\usepackage{url}

\title{MosaicRec: Diagnosing Specification Grounding and Set Construction in Recommendation Agents}

\iclrfinalcopy
\author{%
Zhiyi Shi$^{1,2}$\quad Xi Zhu$^{3}$\quad Kwan Kin Chan$^{4}$\quad Weijing Cheng$^{2}$ \\
\bf Ze Chen$^{2}$\quad Colin Zhuge-Mao$^{4}$\quad Bingxuan Li$^{2}$\quad Yuyang Ye$^{4}$ \\
\bf Shichao Zhu$^{4}$\quad Jimeng Sun$^{2}$\quad Quanzheng Li$^{1}$ \\[3pt]
\normalfont $^{1}$Harvard University\quad $^{2}$University of Illinois at Urbana-Champaign \\
\normalfont $^{3}$Rutgers University\quad $^{4}$TikTok Inc.
}

\begin{document}

\maketitle

\begin{abstract}
Modern recommendation agents can draw on user histories, item catalogs, and external tools to satisfy complex user requests. Their task is not merely to rank plausible items, but to construct recommendation sets that jointly satisfy constraints grounded in distributed evidence. End-to-end success alone cannot reveal whether an agent correctly grounded these constraints, successfully constructed a compliant set, or recovered from an earlier error.
We introduce MosaicRec, a benchmark that separates the post-retrieval recommendation pipeline into specification grounding and set construction, enabling separate evaluation of each stage and diagnosis of their interaction. It targets explicit requests that have a single executable reading, and it measures compliance with the request rather than preference alignment. MosaicRec contains held-out tasks from Goodreads and an independently constructed Amazon split, each paired with a solver-certified feasible specification. Its constraints include personalized predicates that require joining user histories with catalog metadata. The evaluation crosses predicted and gold specifications with language-model and exact constructors, checks specification safety through counterexample search, and compares model-generated recommendations with exact execution of the same cached specifications.
This design reveals stage-specific weaknesses and cross-stage interaction. Under identical common gold specifications, Gemma 4 31B substantially outperforms a similar-sized Qwen3-32B model, revealing a gap in constrained set construction. Separately evaluating intermediate specifications and final recommendations shows that a model constructor that retains the original request and tools can return valid recommendations even when its written specification is unsafe; for GPT-5.6-sol, replacing this stage with exact execution of its predicted specifications reduces end-to-end success. These findings demonstrate how MosaicRec makes individual stages diagnosable while exposing how their interaction shapes final outcomes. Code and data are available at \url{https://github.com/zhiyiscs/MosaicRec}.

\end{abstract}

\section{Introduction}
\label{sec:intro}

Modern recommendation agents can access user histories, item catalogs, and external tools when responding to natural-language requests \citep{geng2022p5,bao2023tallrec,zhang2023instructrec,shang2025agentrecbench}. This becomes challenging when satisfying a request requires combining evidence distributed across these sources. Suppose a reader asks for four recent books carrying the genre tag they read most, by authors they have never read, avoiding main genres they have already explored, with at least three under-the-radar titles and no two sharing a main genre. The request specifies only part of what is needed to evaluate a recommendation: the reader's history determines the most-read tag, the read authors, and the explored genres, while the catalog supplies genre tags, main genres, publication years, and rating counts. A set of books may appear valid when each source is considered separately and still fail once these constraints are combined. Producing a valid recommendation therefore requires both grounding the request in distributed evidence and checking the recommended set as a whole.

\begin{figure*}[t]
\centering
\includegraphics[width=\textwidth]{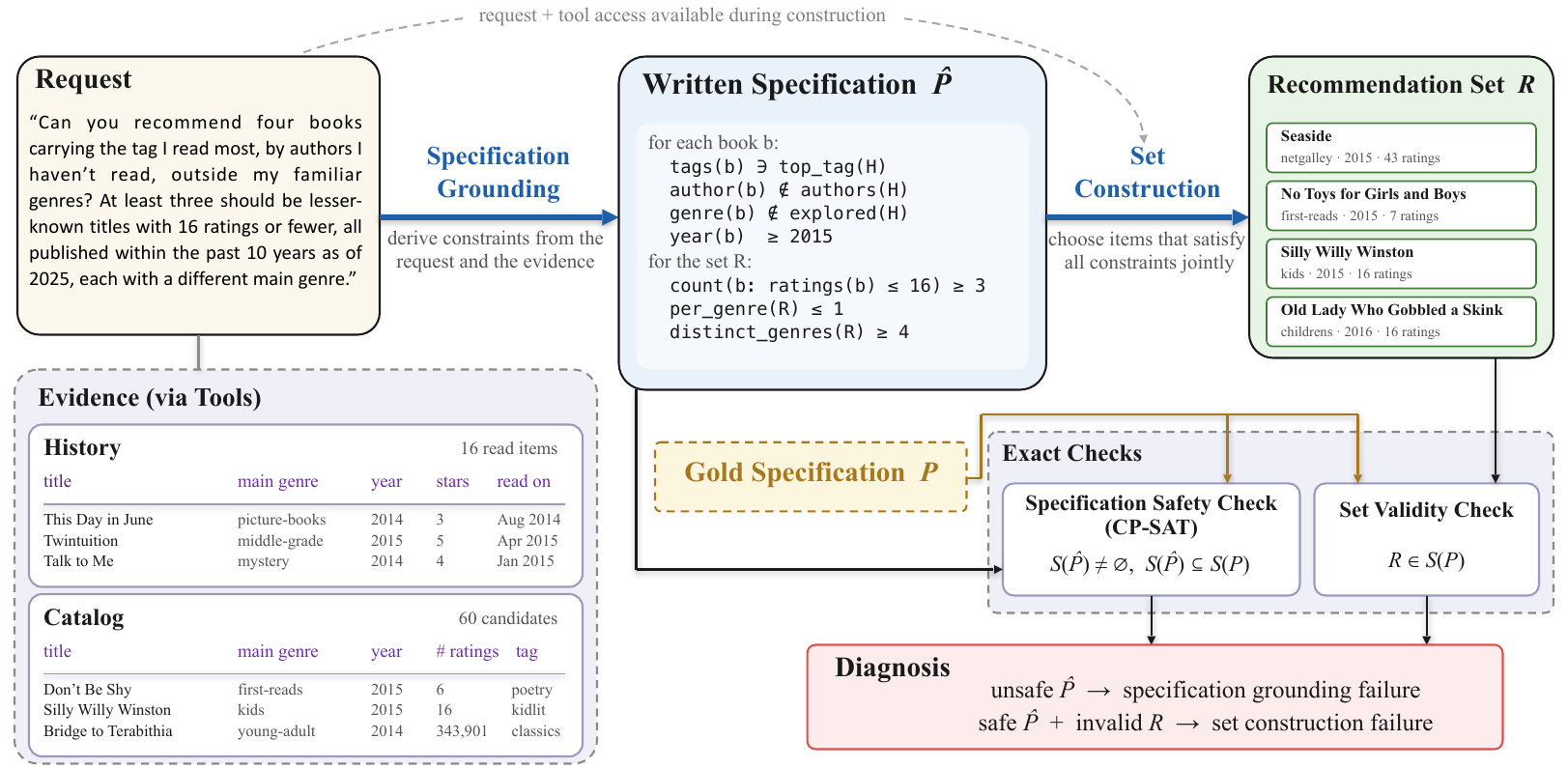}
\caption{Overview of MosaicRec. The agent reads the request and reaches the user's history and the candidate catalog only through tools. \textbf{Specification grounding} turns them into a written specification $\hat P$; the most-read tag and the read authors must be derived from the history, and the explored genres are the reader's most-read main genres apart from that tag. \textbf{Set construction}, during which the request and the tools remain available, returns a set $R$ satisfying every constraint jointly. Two exact checks compare $\hat P$ with the hidden gold specification $P$ (CP-SAT counterexample search) and test $R$ against $P$: an unsafe $\hat P$ is a specification grounding failure; an invalid $R$ under a safe $\hat P$ is a set construction failure.}
\label{fig:overview}
\end{figure*}

Figure~\ref{fig:overview} highlights two distinct capabilities required by this setting. \textbf{Specification grounding} converts the request and retrieved evidence into executable conditions. Both the applicable rules and some of their values may need to be inferred across sources: a constraint such as ``by an author the user has never read,'' for example, requires joining the user's interaction history with catalog metadata. \textbf{Set construction} then selects items that satisfy the grounded conditions simultaneously. This cannot be reduced to filtering items independently, since every selected item may satisfy its local constraints while the set as a whole violates an author quota, genre cap, diversity requirement, or coverage condition. Industrial recommender systems explicitly optimize for such set-level objectives: the final re-ranking stage of production pipelines treats the displayed list as a whole, via author and category caps, freshness and long-tail quotas, and learned re-rankers, with reported online gains over item-wise ranking \citep{liu2022rerank,pei2019prm,ie2019slateq,wilhelm2018dpp}. As language-model agents take on recommendation decisions, they must meet the same set-level requirements; the count, diversity, and long-tail constraints in our benchmark mirror these production rules.

Existing recommendation benchmarks, however, do not directly target this problem. Instruction-following and conversational benchmarks evaluate natural-language constraints \citep{zhang2023instructrec,huang2026recbenchplus,taurec2026}, while tool-based benchmarks expose user histories, item metadata, and reviews \citep{shang2025agentrecbench}, but none jointly evaluates whether an agent can derive request-specific set constraints from distributed evidence, represent them correctly, and then construct a set that satisfies them. Evaluating only the final recommendation therefore conflates distinct failure modes: an agent may ground the specification incorrectly or fail to construct a valid set from a safe one.

We introduce \textbf{MosaicRec}, a benchmark that makes this evidence-to-specification-to-set process executable and diagnosable. Each task provides a natural-language request, a candidate pool, and tools for accessing user history and catalog metadata. The hidden target is an executable conjunction of item-level and set-level predicates, with some predicate values requiring a history--catalog join. We instantiate MosaicRec independently on Goodreads and Amazon, with 100 development tasks and \NTest{} test tasks in each catalog. Every task is certified feasible by an exact solver, so evaluation failures cannot be attributed to impossible requests. Each request is generated from its specification and has a single checkable reading; ambiguous intent, user-written phrasing, and preference prediction are outside the scope.

Beyond measuring end-to-end success, MosaicRec evaluates the written specification and the resulting recommendation set to distinguish failures with unsafe specifications from failures under safe ones. We use an exact constraint solver (CP-SAT) to search for counterexamples: recommendation sets that satisfy the predicted specification but violate the hidden gold specification. This is stronger than checking a single output produced from the predicted specification, since a constructor may happen to return a valid set even when the specification itself permits invalid ones. We therefore attribute failures to grounding when the predicted specification is infeasible or fails the safety check, and attribute a remaining failure to construction only when the specification has passed that check. We additionally test stricter specification equivalence. Two complementary diagnostics further separate the stages. Gold-specification construction gives the model constructor the hidden gold specification in place of its own, measuring construction ability free of grounding errors. Paired solver replay executes each model's cached predicted specification with CP-SAT and compares the result with the model's own recommendation on the same task, testing whether exact execution of a written specification helps or hurts.

Across five models from three providers and both MosaicRec catalogs, similarly sized Qwen3-32B and Gemma 4 31B show markedly different construction reliability under gold specifications, while GPT-5.6-sol exhibits no observed failures on the benchmark test tasks or five harder construction stress splits. Paired solver replay further shows that exact execution is not uniformly beneficial: replacing the model constructor with CP-SAT helps models with weaker construction but hurts those with stronger construction, such as GPT-5.6-sol. When the written specification is unsafe, model constructors, which retain the original request and tools, can sometimes still return a valid set, whereas exact solver execution of that specification removes this opportunity. Together, these results illustrate the value of an explicit specification as an intermediate representation: it allows failures to be attributed to a specific stage, and it reveals behavior that end-to-end success conceals, such as a constructor returning a valid set despite an unsafe written specification.

Our contributions are:
\begin{itemize}

\item \textbf{Benchmark.} We introduce MosaicRec, a solver-certified benchmark for set recommendation under distributed evidence, instantiated independently on Goodreads and Amazon.

\item \textbf{Diagnostic framework.} We jointly assess specification safety and set validity using exact counterexample search, gold-specification construction, and paired solver replay.

\item \textbf{Empirical diagnosis.} Construction reliability under gold specifications can differ markedly between similarly sized models, and exact execution of a model's own specification helps weaker constructors but hurts stronger ones, which can return valid sets despite unsafe written specifications.

\end{itemize}

\section{Related Work}
\label{sec:related}

\begin{table*}[t]
\centering
\caption{Comparison with closely related recommendation-agent benchmarks along the path from external evidence to a valid set: external data access, grounding constraint values from multiple sources, global constraints on the returned set, guaranteed feasibility, and grounding-versus-construction diagnosis. A checkmark means explicitly required and evaluated; $\sim$ means partial or weaker support.}
\label{tab:related}

\scriptsize
\setlength{\tabcolsep}{2.25pt}
\renewcommand{\arraystretch}{1.15}

\begin{tabular*}{\textwidth}{@{\extracolsep{\fill}}lccccc@{}}
\toprule
Benchmark
& \shortstack{Tool\\Use}
& \shortstack{Cross-Source\\Grounding}
& \shortstack{Global Set\\Constraints}
& \shortstack{Certified\\Feasible}
& \shortstack{Failure\\Diagnosis} \\
\midrule

RecBench+~\cite{huang2026recbenchplus}
& $\times$
& $\times$
& $\times$
& $\times$
& $\times$ \\

AgentRecBench~\cite{shang2025agentrecbench}
& $\checkmark$
& $\times$
& $\times$
& $\times$
& $\times$ \\

$\tau$-Rec~\cite{taurec2026}
& $\checkmark$
& $\times$
& $\times$
& $\sim$
& $\times$ \\

RecoAtlas~\cite{aouali2026recoatlas}
& $\checkmark$
& $\sim$
& $\times$
& $\times$
& $\times$ \\

\midrule

\textbf{MosaicRec}
& $\checkmark$
& $\checkmark$
& $\checkmark$
& $\checkmark$
& $\checkmark$ \\

\bottomrule
\end{tabular*}
\end{table*}

\paragraph{Language models and recommendation agents.}
Early work tunes language models on interaction
data~\cite{geng2022p5,bao2023tallrec} or prompts them to rank
candidates~\cite{hou2024zeroshot}; InstructRec~\cite{zhang2023instructrec} additionally
lets users express preferences in language. RecBench+~\cite{huang2026recbenchplus} broadens the query space to condition- and
profile-based requests, but evaluates conditions per item rather than over the
joint output. AgentRecBench~\cite{shang2025agentrecbench} provides tools for accessing user histories, item metadata, and reviews to rank candidate items. Conversational benchmarks evaluate how agents clarify user needs through dialogue. $\tau$-Rec~\cite{taurec2026} assesses whether agents can recommend a movie that satisfies user constraints elicited through conversation. Like RecBench+ and $\tau$-Rec, MosaicRec constructs its requests rather than collecting them from users, which is what permits exact verification. MosaicRec brings these two settings together, requiring agents to interpret conversational constraints in the context of user history and recommend a set of items that jointly satisfies those constraints.

\paragraph{Set-aware recommendation.}
Recommendation considers not only the relevance of individual items but also
the quality of the recommended set as a whole. Prior work optimizes such sets
for diversity, calibration, and joint
utility~\cite{carbonell1998mmr,chen2018dpp,steck2018calibrated,ie2019slateq,abdollahpouri2019popularity},
typically under a predefined objective.
RecoAtlas~\cite{aouali2026recoatlas} extends this line of work to recommendation
agents that search a large catalog and produce comparative or bundle reports.
These outputs are evaluated using held-out recovery, learned behavior-grounded
utilities, and language-model judgments.
MosaicRec requires agents to derive request-specific constraints from user
instructions and supporting evidence, then construct a set that satisfies
them jointly. It evaluates the resulting set against executable item-level
and set-level predicates and checks the agent's specification separately,
allowing failures to be attributed to specification grounding or construction
under a fixed priority rule.

\paragraph{Executable agent evaluation.}
AgentBench~\cite{liu2024agentbench}, WebArena~\cite{zhou2024webarena},
ToolLLM~\cite{qin2023toolllm}, and $\tau$-bench~\cite{yao2024taubench}
evaluate agents through interaction with environments and tools.
MosaicRec focuses on executable verification of recommendation sets and
their underlying specifications. It additionally analyzes ReAct-style
tool traces~\cite{yao2023react} to measure whether agents access the
required sources, resolve history items to catalog metadata, and encode
derived facts in their specifications.
IFEval~\cite{zhou2023ifeval} similarly checks instruction following
through executable constraints, but evaluates properties of generated
text rather than evidence-derived constraints on a recommendation set.
MosaicRec uses the public Goodreads
corpus~\cite{wan2018monotonic,wan2019spoiler}, distributed through the
AgentSociety Challenge~\cite{yang2025agentsociety}. We build on these
data to introduce new tasks, constraint annotations, solvers, and
diagnostic evaluations.

Table~\ref{tab:related} summarizes
how the compared benchmarks cover individual aspects of this evaluation,
while MosaicRec combines them in a single framework. Agents derive
request-specific constraints from accessible evidence and construct a
recommendation set that satisfies them jointly. Each task is certified
feasible, and exact checks of both the returned set and the agent's
specification support failure attribution to grounding or construction
under a fixed priority rule.

\section{Task and Benchmark}
\label{sec:benchmark}

\paragraph{Executable set recommendation.}
A task presents an agent with a user $u$, a candidate pool $C_u$, a target
size $k$, and a request $q$. History $H_u$ and catalog metadata
$\mathcal{M}$ are accessible only through tools. Each request is paired with an
executable specification $P_q$, hidden from the agent, that formalizes what it requires. The
agent returns a set $R\subseteq C_u$ with $|R|=k$ and succeeds only if all
predicates hold:
\begin{equation}
  \mathrm{CSR}=\frac{1}{|\mathcal{T}|}\sum_{t\in\mathcal{T}}
  \mathbf{1}\!\left[\bigwedge_{\phi\in P_{q_t}}
  \phi(R_t,H_{u_t},\mathcal{M})\right].
\end{equation}
CSR is all-or-nothing per task and does not need model judge. It measures compliance with an explicit request and is not a measure of preference alignment (Appendix~\ref{app:full-results}). Some predicates
check items independently; others constrain the returned set jointly, via author quotas,
genre coverage, or long-tail counts. Cross-source predicates
further involve values that are never stated in the request and must be
derived from accessible evidence, such as the set of authors appearing in
the users' history.
Table~\ref{tab:benchmark} lists the eight constraint
families.

\begin{table*}[!t]
\centering
\caption{The eight constraint families. Level: checked on each item or on the returned set. Counts are test tasks containing the family; a task may contain several.}
\label{tab:benchmark}
\small
\begin{tabular*}{\textwidth}{@{\extracolsep{\fill}}lllr@{}}
\toprule
Family & Requirement & Level & Tasks \\
\midrule
preference & Include or exclude requested genres & Item & 900 \\
temporal & Respect publication dates and prior reading & Item & 900 \\
interest & Include or exclude requested shelves & Item & 290 \\
keyword & Match a requested keyword & Item & 524 \\
cross\_source & Apply author, genre, or shelf facts derived from history & Both & 584 \\
count & Meet set size and author or genre quotas & Set & 900 \\
diversity & Limit genre concentration or require genre coverage & Set & 340 \\
long\_tail & Include enough long-tail items & Set & 625 \\
\bottomrule
\end{tabular*}
\end{table*}

\paragraph{Construction.}
MosaicRec builds 1{,}000 tasks from Goodreads histories and 1{,}000 from
Amazon reviews, split into 100 development and 900 test tasks each. A
chronological 70/30 cut yields the observed history and the later highly
rated positives. Starting from a feasible positive set, the builder derives
constraints and adds candidates sampled from targeted violation categories,
plausible distractors, and popular items. Categories include publication-year,
excluded-genre, prior-reading, and history-derived violations. Candidates may
violate zero or more item-level predicates; the builder records these
classes after checking the complete item-level specification. Candidate order is shuffled, no tool exposes the positive
set or the hidden specification, and history tools are restricted to the
pre-cut window. Each task contains 60 candidates and asks for three to eight items. Genre labels are an item's most popular user shelves after removing status and ownership shelves, with the most popular remaining shelf as the main genre; every relative time constraint states its reference year (Appendix~\ref{app:benchmark-details}).

\paragraph{Recoverability and feasibility.}
A request can state a value literally, paraphrase it deterministically, or
give a derivation rule whose value must be computed from history. A checker
recomputes every inferred value from the frozen evidence and rejects ties or
labels that the stated rule does not uniquely determine; all \NTest{} test tasks in the books pass. The checker uses the full frozen metadata, not the model-visible evidence; Appendix~\ref{app:conventions} reports one derived value, the target genre, whose counting rule the model is not told.
Separately, an exact constrained-set solver certifies that
every task has a valid answer, so no failure can be attributed to an infeasible task.
The Amazon split reuses the predicate definitions,
checker, evaluator, and certification pipeline, adapting only the domain
vocabulary and taxonomy, and dropping fields absent from Amazon data, such as
publication year.

\paragraph{Agent interface and scope.}
Agents can page through history and metadata, search or summarize the pool,
and check a proposed set against their own working specification. The
verifier reports which stated predicates a set violates, but it cannot reveal
constraints the agent never wrote down. MosaicRec starts after candidate
retrieval: it isolates the problem of turning a fixed pool into a request-compliant set;
 candidate generation, relevance learning, open-ended clarification, ambiguous requests, and user-written requests are out of scope.
 Appendix~\ref{app:benchmark-details}
details construction, predicates, tools, and quality controls.

\section{Diagnostic Protocol}
\label{sec:methodology}

\subsection{Crossing specification and constructor}
\label{sec:decomposition-protocol}

An end-to-end score cannot say whether an agent misunderstood the request or
failed to act on a correct understanding. To examine both, we cross two
specifications (predicted and gold) with two constructors (the language model
and an exact solver). Table~\ref{tab:crossing} names the four cells; the
first three columns of Table~\ref{tab:core-results} report them.

\textbf{E2E} (predicted specification, model constructor) is the deployed
agent: the model writes the specification from the request and tools and
then constructs the set itself, so its CSR conflates grounding and
construction.

\textbf{Pred+Solver} (predicted specification, solver constructor) keeps
the model's grounding but hands the written specification to a deterministic depth-first constructor with a node budget (Appendix~\ref{app:benchmark-details}),
so it measures what the written specification alone supports under solver-based construction; comparing it with E2E asks whether the model's
own construction adds or removes value (Section~\ref{res:handoff}).

\textbf{Gold+LLM} (gold specification, model constructor) injects the hidden
gold specification directly into agent state and asks the model only to
construct, so it isolates construction from grounding; the request is never
parsed a second time. The remaining cell, gold specification with the solver, is
the feasibility oracle and reaches 1.000 by certification.

\begin{table}[t]
\centering
\small
\caption{The four specification--constructor cells. Rows fix the specification, columns the constructor; the three named cells are the CSR columns of Table~\ref{tab:core-results}.}
\label{tab:crossing}
\begin{tabular}{@{}l>{\raggedright\arraybackslash}p{0.34\textwidth}>{\raggedright\arraybackslash}p{0.38\textwidth}@{}}
\toprule
 & Language-model constructor & Solver constructor \\
\midrule
Predicted specification & \textbf{E2E}: the deployed agent; grounding and construction both by the model & \textbf{Pred+Solver}: model grounding, solver construction; what the written specification alone supports \\
Gold specification & \textbf{Gold+LLM}: gold specification injected, model constructs; isolates construction & Gold+Solver: feasibility oracle, 1.000 by certification \\
\bottomrule
\end{tabular}
\end{table}

Executing a specification once is not enough to judge it: a missing
predicate can be masked by favorable solver tie-breaking. Let
$\mathcal{S}(\hat P)$ and $\mathcal{S}(P)$ denote the candidate sets admitted by
the predicted and gold specifications. We call $\hat P$ safe when
\begin{equation}
  \mathcal{S}(\hat P)\neq\varnothing
  \quad\text{and}\quad
  \mathcal{S}(\hat P)\subseteq\mathcal{S}(P).
\end{equation}
CP-SAT first checks that $\hat P$ is satisfiable at all, then searches for a set
that satisfies $\hat P$ while violating some active gold predicate. A witness
proves unsafety; if $\hat P$ is satisfiable and no such witness exists, it is safe.
The resulting taxonomy is simple: an unsatisfiable prediction cannot answer
the request, a satisfiable but unsafe prediction admits at least one
gold-invalid set, and a safe prediction can be passed to exact
construction without risk of gold violations. Within the safe class, equivalence
$\mathcal{S}(\hat P)=\mathcal{S}(P)$ additionally demands that the prediction
preserve every gold-valid answer. Safety permits over-restriction and does not imply complete request understanding. We report both rates, using safety for attribution and equivalence as a stricter check.

A failed end-to-end run is attributed to grounding if $\hat P$ is unsafe and to construction otherwise, following an earliest-blocking-stage convention. The two events are disjoint
and sum exactly to $1-\mathrm{CSR}$. We additionally condition construction
failure on safety, separating the failure rate within that subset from
how often a usable specification is produced. Safe subsets differ across
models, however, so this conditioning does not control task difficulty;
the common gold-specification tasks provide the controlled construction comparison. This is not a causal decomposition: an unsafe specification can coexist with construction errors, which this priority rule absorbs into grounding.

\subsection{Grounding trace}
\label{sec:evidence}

The tool traces support three complementary measurements.
Source reached averages coverage of the required acquirable source
categories; entities resolved averages the fraction of history item
identifiers joined to metadata; and operationalized measures, for each derivable gold fact, whether it appears in a history-derived list predicate of the submitted specification, averaged over predicates.
Their denominators differ, so differences between columns are not stage-wise
losses. The trace summaries cover the full rollout, including construction
retrieval after the specification was submitted. They measure
the association between retrieval and the submitted specification, not the evidence available at submission time. Appendix~\ref{app:cpsat} gives the
CP-SAT encoding and its validation; Appendix~\ref{app:diagnostics} gives the
trace and predicate-level diagnostics.

\subsection{Paired solver replay}
\label{sec:handoff-method}

The two predicted-specification cells use separate grounding rollouts;
the gold-specification cells bypass grounding. Differences between the
predicted cells therefore cannot isolate the effect of executing a fixed
specification exactly. To measure that effect directly, we perform a paired
constructor-substitution experiment: for each end-to-end rollout, we hold the
task and the cached specification $\hat P_t$ fixed and replace the model
constructor with CP-SAT, compiling the identical object to unbounded CP-SAT
and comparing the solver's answer with the set the rollout returned. We refer
to this intervention as paired solver replay. The solver sees metadata and $\hat P_t$ but not the request or gold constraints.
The LLM constructor starts a fresh conversation with $\hat P_t$ and the original
request and can retrieve evidence again; the parser conversation is not
carried forward. The replay therefore evaluates exact execution of the written specification as a policy. It compares two execution policies and does not identify whether a model constructor repairs the specification or solves the request again.
Because each pair shares both task and
specification, exact McNemar tests apply to the discordant outcomes. We then
stratify by safety to compare replay outcomes under safe and unsafe written specifications.

\section{Experiments}
\label{sec:experiments}

\paragraph{Setup.}
We evaluate Qwen3-32B, Gemma 4 31B, GPT-4o-mini, GPT-4o, and GPT-5.6-sol on all \NTest{} held-out tasks in each catalog. Open-weight models run locally with vLLM. Main runs use the standard tool tier, a 16-step parsing budget with one additional forced-submit retry, and a separate 12-step construction budget. Gold-specification runs bypass parsing.

\begin{table*}[!t]
\centering
\caption{Core results on all 900 Goodreads test tasks. The first three columns cross specification and constructor (Table~\ref{tab:crossing}). Pred+Solver uses the depth-first constructor on a separate parser rollout. Safe/Equiv evaluate the end-to-end rollout's specification: safe admits only gold-valid sets; equivalent also preserves every gold-valid answer. $F_{\rm ground}$: share of all tasks failing with an unsafe specification; $F_{\rm construct\mid safe}$: failure rate given a safe specification.}
\label{tab:core-results}
\small
\begin{tabular*}{\textwidth}{@{\extracolsep{\fill}}lccccccc@{}}
\toprule
& \multicolumn{3}{c}{Observed CSR} & \multicolumn{4}{c}{End-to-end diagnosis}\\
\cmidrule(lr){2-4}\cmidrule(lr){5-8}
Model & Pred+Solver & Gold+LLM & E2E & Safe & Equiv &
$F_{\rm ground}$ & $F_{\rm construct\mid safe}$\\
\midrule
Qwen3-32B & \CsrQwenHybrid{} & \CsrQwenGoldSpecLLM{} &
\CsrQwenEndToEnd{} & \SpecQwenEndcorrect{} & \SpecQwenEndEquiv{} &
\AttrQwenGround{} & \AttrQwenBuildGivencorrect{}\\
Gemma 4 31B & \CsrGemmaHybrid{} & \CsrGemmaGoldSpecLLM{} &
\CsrGemmaEndToEnd{} & \SpecGemmaEndcorrect{} & \SpecGemmaEndEquiv{} &
\AttrGemmaGround{} & \AttrGemmaBuildGivencorrect{}\\
GPT-4o-mini & \CsrMiniHybrid{} & \CsrMiniGoldSpecLLM{} &
\CsrMiniEndToEnd{} & \SpecMiniEndcorrect{} & \SpecMiniEndEquiv{} &
\AttrMiniGround{} & \AttrMiniBuildGivencorrect{}\\
GPT-4o & \CsrHybrid{} & \CsrGoldSpecLLM{} & \CsrEndToEnd{} &
\SpecEndcorrect{} & \SpecEndEquiv{} & \AttrGround{} &
\AttrBuildGivencorrect{}\\
GPT-5.6-sol & \CsrSolHybrid{} & \CsrSolGoldSpecLLM{} &
\CsrSolEndToEnd{} & \SpecSolEndcorrect{} & \SpecSolEndEquiv{} &
\AttrSolGround{} & \AttrSolBuildGivencorrect{}\\
\bottomrule
\end{tabular*}
\end{table*}

\begin{figure*}[t]
\centering
\includegraphics[width=\textwidth]{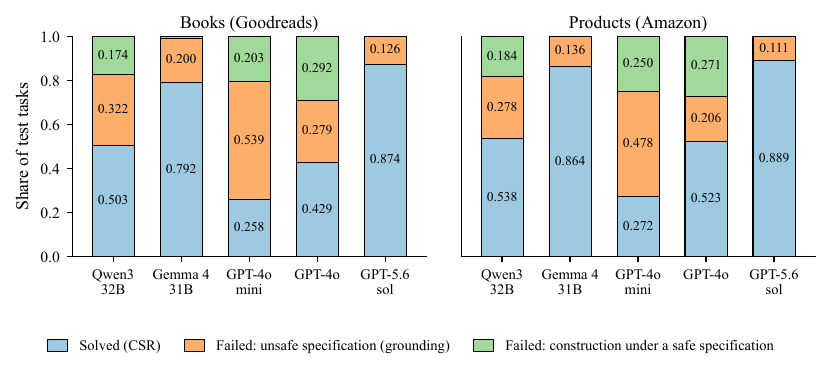}
\caption{Failure attribution across catalogs. Each bar partitions \NTest{} tasks into solved (CSR), failed with an unsafe specification (grounding), and failed with a safe specification (construction).}
\label{fig:diagnosis}
\end{figure*}

\subsection{Similar-sized models exhibit different failure modes}
\label{sec:robustness}

Despite similar parameter counts, Qwen3-32B and Gemma 4 31B differ substantially in end-to-end CSR: \CsrQwenEndToEnd{} versus \CsrGemmaEndToEnd{} (Table~\ref{tab:core-results}). The strongest controlled evidence of a construction gap comes from the common gold-specification tasks (Gold+LLM): Qwen constructs a valid set on 67.7\% of tasks, compared with 97.6\% for Gemma, a 29.9 percentage-point difference. %

Family-level results locate construction weaknesses in joint composition requirements (Table~\ref{tab:calibration}): with gold specifications, Qwen satisfies long-tail and diversity constraints at rates of 0.771 and 0.776, compared with 0.984 and 0.985 for Gemma. Similar parameter counts therefore do not imply similar construction reliability.

\subsection{Specification safety and gold-specification construction}
\label{sec:constraint-bottleneck}

GPT-5.6-sol exhibits no construction failures when its predicted specification is safe (Figure~\ref{fig:diagnosis}, left) and achieves 1.000 observed CSR with gold specifications (Table~\ref{tab:core-results}). Its Goodreads specification safety/equivalence rates are \SpecSolEndcorrect{}/\SpecSolEndEquiv{}, respectively. On the 621 tasks that name the target genre, the rates are 0.878/0.857 and end-to-end CSR is 0.961; the other tasks are subject to an under-communicated counting convention (Appendix~\ref{app:conventions}). We investigate whether this performance depends on repeated verifier-guided search and whether more demanding construction tasks expose failures.

The implemented verifier-guided local search achieves only 0.268 CSR with 12 proposals, improving to 0.599 and 0.840 with 100 and 500 proposals, respectively (Table~\ref{tab:calibration}). In contrast, GPT-5.6-sol averages just 1.01 verifier calls per task on the main test split (Table~\ref{tab:probes}). This indicates that its success does not depend on repeatedly querying the verifier to find a valid set.

Across five gold-specification stress splits varying pool size, set size, scarcity, competing constraints, and numeric requirements, the estimated solution density drops from 0.4082 on the main test split to 0.0001 on the numeric probe. On that probe, Search-500 achieves only 0.033 CSR, while GPT-5.6-sol maintains 1.000 across all five stress splits (Figure~\ref{fig:probes} in Appendix~\ref{app:replication}).

\subsection{Model constructors can succeed where exact execution fails}
\label{res:handoff}

\begin{figure*}[t]
\centering
\includegraphics[width=0.8\textwidth]{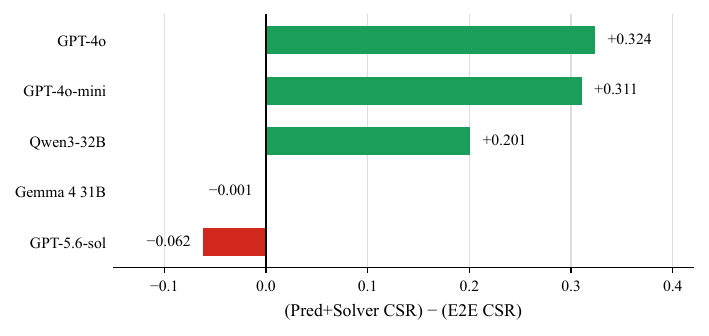}
\caption{Exact solver execution versus end-to-end construction on Goodreads. Each bar is Pred+Solver CSR minus E2E CSR from Table~\ref{tab:core-results}: the model's written specification from a separate parser rollout, executed by the depth-first constructor, versus the model constructing the set itself.}
\label{fig:handoff}
\end{figure*}

Figure~\ref{fig:handoff} compares the two predicted-specification cells of Table~\ref{tab:core-results}: executing the model's written specification with the solver constructor (Pred+Solver) versus letting the model construct the set itself (E2E). Exact execution raises CSR for GPT-4o, GPT-4o-mini, and Qwen3-32B, leaves Gemma 4 31B essentially unchanged, and lowers it for GPT-5.6-sol.

The two cells use separate grounding rollouts, so the fixed-specification comparison is the paired replay (Table~\ref{tab:solver-handoff}); its breakdown by specification safety explains this divergence. CP-SAT succeeds whenever the specification it receives is safe. When it is unsafe, however, the model constructor retains access to the original request and retrieval tools and can still return a gold-valid set. On Goodreads, GPT-5.6-sol returns valid answers for 27 of the 112 tasks with infeasible predicted specifications. ``Recovery'' is used operationally: the replay does not show whether the constructor repairs the specification or re-solves the request, and 107 of these 112 specifications arise on derived-genre tasks (Appendix~\ref{app:conventions}). The replay effect keeps its sign for every model and catalog on the tasks that name the target genre (Table~\ref{tab:named-replay}).

Thus, exact execution benefits models whose construction errors outweigh their recoveries, but hurts models such as GPT-5.6-sol for which the recoveries it forecloses outweigh the construction errors it repairs.

\subsection{The main diagnostic patterns persist across catalogs}
\label{sec:cross-catalog}

All five models have end-to-end results on \NTest{} Amazon tasks as well as Goodreads; three models have paired solver replay on both catalogs. On Amazon, Qwen3-32B has construction-attributed failures on 18.4\% of all tasks, compared with 17.4\% on Goodreads. Gemma 4 31B and GPT-5.6-sol have none on Amazon (Figure~\ref{fig:diagnosis}). Solver replay changes Amazon CSR by $+16.3$, $-5.4$, and $-6.3$ percentage points for Qwen, Gemma, and GPT-5.6-sol, respectively, preserving the direction observed on Goodreads (Table~\ref{tab:solver-handoff}). These diagnostic patterns thus persist across catalogs under the shared generation and evaluation pipeline.

The attribution pattern is also robust to a stricter grounding criterion. Conditioning on strict equivalence rather than safety, which additionally requires the written specification to preserve every gold-valid answer, changes each model's conditional construction-failure rate by at most \StrictMaxShift{} under either catalog and leaves it at zero wherever it was already zero (Table~\ref{tab:strictness}). The two criteria differ exactly on the over-restricted class, safe specifications that exclude some gold-valid answer, which holds between 1.3\% and 14.4\% of tasks across models and catalogs.

\section{Discussion and Limitations}
\label{sec:discussion}

\paragraph{Architectural implication.}
Explicit specifications are useful because they provide an inspectable and
verifiable interface between grounding and construction. Our paired replay
results further show that the utility of exact execution depends on the
quality of this interface. Exact execution reliably realizes safe
specifications, but it cannot in general recover information omitted or
misrepresented during grounding. This suggests a design in which
specifications are validated against the original request and supporting
evidence before exact execution, with revision when necessary. More broadly,
the paired analysis characterizes how specification quality and constructor
choice interact under the evaluated protocol.

\paragraph{Construction headroom.}
Under gold specifications, the strongest evaluated models achieve very high
construction success: Gemma approaches full success and GPT-5.6-sol has no
observed failures on the tested tasks. Harder construction settings that vary set size, candidate scarcity,
interacting quotas, aggregate numeric constraints, and verifier availability
sharply reduce the density of valid solutions and defeat model-free search,
yet the strongest model still solves every tested instance. The current
construction axes therefore offer limited resolution among the strongest
constructors, which does not mean that constrained set construction is
solved. Future benchmark extensions
could introduce qualitatively different forms of coupling, such as longer
evidence chains, interacting budgets, or constraints whose feasible regions
require additional evidence acquisition.

\paragraph{Scope and uncertainty.}
Our results characterize five models, two independently instantiated catalogs,
and a fixed agent protocol. Each configuration is evaluated once per task;
accordingly, the reported intervals quantify variation across tasks rather
than repeated-rollout variability, and very small differences should be
interpreted cautiously. The semantic guarantees hold with respect to the
finite candidate pools and executable specifications. Both source catalogs
are public, so pretraining exposure cannot be ruled out, although success
still requires satisfying task-specific constraints over held-out instances. The study covers the post-retrieval setting with explicit, specification-generated requests that have a single executable reading. User-written requests are not evaluated, CSR is not related here to user satisfaction, and the target-genre convention qualifies the full-split grounding rates (Appendix~\ref{app:conventions}).
Structured grounding methods, ambiguous or conflicting requests, candidate
retrieval, further domains, and repeated rollouts remain open. Reported perfect or near-perfect construction scores should
therefore be read as empirical results for the evaluated configurations

\section{Conclusion}
\label{sec:conclusion}

MosaicRec makes the post-retrieval recommendation pipeline executable: an
agent must derive constraints from evidence scattered across a request,
a history, and a catalog, then construct a globally valid set on a task
certified to be feasible. Exact semantic checks and controlled
experiments on MosaicRec show that the strongest tested constructors approach or reach
perfect observed success under gold specifications. Paired solver replay shows that exact execution of the written specification helps three
models and hurts two, with outcomes depending on both construction reliability
and the sufficiency of the written interface.
Agent designers should validate and revise specifications before executing
them, rather than delegating unconditionally; evaluators should measure
specification safety and set validity alongside end-to-end success.

\subsection*{AI use statement}
Generative AI assistance was used during manuscript revision to review the
methodology and interpretation of existing results, edit the text, update
reporting and check numerical consistency. The language models evaluated as experimental agents are
identified in Section~\ref{sec:experiments}. The authors retain responsibility
for the final manuscript and its claims.

\bibliographystyle{iclr2027_conference}
\bibliography{mosaicrec}

\appendix

\section{Deciding Specification Safety}
\label{app:cpsat}

\paragraph{Encoding.}
For each task we build one Boolean variable per candidate item, indicating
whether the item is selected. Item-level predicates fix the corresponding
variables; cardinality, per-genre and per-author caps, distinct-genre coverage,
new-author counts, and long-tail quotas become linear constraints over those
variables. Caps are weighted sums rather than membership counts, so an item
listing the same author twice contributes twice, matching the evaluator.
Safety of a predicted specification $\hat P$ against gold $P$ is decided with
CP-SAT: one initial call establishes that $\hat P$ is satisfiable,
then one counterexample query per active gold predicate searches for a set that satisfies
$\hat P$ and violates that predicate; since $\neg P$ is a disjunction over active
predicates, one feasibility problem per predicate covers it. A witness proves
unsafety, and infeasibility for every predicate proves
$\mathcal{S}(\hat P)\subseteq\mathcal{S}(P)$.

\paragraph{Validation.}
We run the solver with no time limit and no node budget. A safety
certificate requires conclusive feasibility and infeasibility statuses;
a timeout or unknown status would not constitute a proof. Each returned counterexample is re-checked
with the benchmark evaluator, and a witness the evaluator does not confirm
raises an error rather than being counted. On small candidate pools we compare
CP-SAT against exhaustive enumeration of all subsets and require exact
agreement on both the safety verdict and the set of violated predicates.

\paragraph{Equivalence.}
Deciding equivalence adds a third family of CP-SAT calls. Completeness,
$\mathcal{S}(P)\subseteq\mathcal{S}(\hat P)$, is the mirror image of safety: for
each active predicate of $\hat P$ we search for a set that satisfies gold and
violates that predicate, and a witness proves that $\hat P$ excludes a gold-valid
set. Equivalence is safety together with completeness, and both directions
are validated against exhaustive enumeration on small pools as above.
Appendix~\ref{app:strictness} reports the end-to-end rates and what the gap
between the two tests costs. The solver-backed cell behaves the same way:
Qwen3-32B reaches \SpecQwenEquiv{} against \SpecQwencorrect{} safe, Gemma 4 31B
\SpecGemmaEquiv{} against \SpecGemmacorrect{}, GPT-4o-mini \SpecMiniEquiv{}
against \SpecMinicorrect{}, GPT-4o \SpecEquiv{} against \Speccorrect{}, and
GPT-5.6-sol \SpecSolEquiv{} against \SpecSolcorrect{}.

The safety--equivalence gap is widest for GPT-4o in the books
solver-backed cell. Class proportions are descriptive and do not establish
a capability ordering. We report safety alongside equivalence because safety is
the criterion the attribution needs. A specification that is safe in this
benchmark is also satisfiable, so it admits at least one set and admits only
gold-valid sets; a failure under such a specification is one that a correct
constructor would have avoided, which is exactly what $F_{\rm build}$ is meant
to count. Charging those failures to grounding instead would attribute to the
parser a task that its own output was sufficient to solve.

\paragraph{Implementation self-check.}
The solver-backed agent is by construction the composition of the parser with
the benchmark solver, so recomputing its score offline from cached
specifications has to reproduce the online score task by task. Across all
\SelfCheckTotal{} test tasks both are \SelfCheckRate{} and they agree on all
\SelfCheckAgree{} tasks individually. This checks the offline pipeline; it says
nothing about whether executing a specification once is a good measure of
grounding, which is the question safety answers.

\paragraph{Same-specification constructor replay.}
The paired solver replay of Section~\ref{sec:handoff-method} uses the satisfiability half
of the same CP-SAT encoding. For each cached end-to-end specification it asks
for one feasible set with no objective, one search worker, and no time limit,
then validates the returned set with the benchmark evaluator. The replay is
deterministic and changes neither the specification nor the candidate pool.
When the specification is safe, tie-breaking is irrelevant because every
feasible set is gold-valid; this is why the exact solver reaches 1.000 on every
safe slice in Table~\ref{tab:solver-handoff}. When it is unsafe, the score of
one execution can depend on which admitted set the solver selects and is not a
safety certificate. We therefore use the unsafe-slice execution rate to
explain the observed replay outcomes, while the stronger architectural conclusion is
set-theoretic: satisfying an unsafe specification alone does not guarantee
request satisfaction; recovering such a guarantee requires information outside
that interface.

\section{Benchmark Construction and Interface}
\label{app:benchmark-details}

\paragraph{Histories and positives.}
Goodreads interactions are ordered by date and cut at the 70th percentile.
The earlier window is the history exposed to the agent; later items rated at
least four stars and absent from the earlier window form the positive set.
Readers need at least twelve dated interactions. The same abstraction is used
for Amazon reviews through a domain adapter.

\paragraph{Item fields.}
For Goodreads, an item's genre tags are its twenty most popular user shelves
after removing a fixed list of status and ownership shelves (for example
\texttt{to-read}, \texttt{owned}, \texttt{kindle}); the most popular
remaining shelf is the main genre used by the diversity and history-genre
predicates. Shelves are user-generated, so a small share of main genres are
activity labels rather than topics: in the test candidate pools 1.7\% of
items have a main genre such as \texttt{netgalley} or \texttt{first-reads},
and such a label enters the requested genre of 5 of 900 tasks and the
explored-genre list of 4 of the 92 tasks that carry one. Predicates are
evaluated against the recorded labels, so scoring is exact with respect to the
released metadata, but the semantic validity of those few constraints is
correspondingly weaker. Amazon uses the catalog's category taxonomy, which has
no such labels. Relative time constraints are rendered with an explicit
reference year (2025) stated in the request, so ``within the last ten years''
is well defined regardless of when the history ends.

\paragraph{Tools and solver.}
Agents can page through history and item metadata, search and summarize the
candidate pool, and check a set against their working specification. Metadata
is returned in pages of ten in the standard tool tier and includes the primary-genre field and the first eight entries of the genre-tag and shelf lists. The solver constructor of the Pred+Solver cell (Table~\ref{tab:core-results}, Figure~\ref{fig:handoff}) reads pool metadata
directly and performs depth-first search after item-level filtering, with
admissible bounds for set-level predicates and a budget of 60{,}000 search nodes. Candidates are ordered by how many unmet lower-bound requirements they help satisfy, then by popularity; the first valid set is returned, and a task with no returned set is scored as a failure. Under the node budget the search is not complete, so a missing answer does not certify infeasibility. In the cached Pred+Solver runs it returns no valid set on 8 of 703 safe specifications for GPT-5.6-sol, 4 of 572 for GPT-4o, and 4 of 546 for Qwen3-32B on Goodreads, and on 13 of 646 for GPT-4o and 2 of 581 for Qwen3-32B on Amazon; the other five model--catalog pairs have none. We have not confirmed that the budget is the cause in each case. Feasibility certification uses the same search without a budget. One selected answer need
not maximize success against hidden gold when that specification is unsafe.
The semantic checks and paired replay instead use CP-SAT.

\section{Complete System Results}
\label{app:full-results}

Table~\ref{tab:main} reports confidence intervals, item-level violations,
future-item overlap, and token cost in addition to CSR. Future overlap is
context rather than the target: only \CompatFuture{} of later highly rated
items satisfy the corresponding request, while \ValidUnobserved{} of items in
a certified valid answer are absent from observed future behavior.

\paragraph{Compliance and behavioral overlap.}
CSR measures compliance with an explicit request. Compliance is necessary for a good recommendation under such a request but not sufficient, and CSR does not rank compliant sets by how well they match the user's taste. In Table~\ref{tab:main} the five end-to-end agents are ordered identically by CSR and by Recall@10 against observed future items (GPT-4o-mini 0.258/0.287, GPT-4o 0.429/0.352, Qwen3-32B 0.503/0.375, Gemma 4 31B 0.792/0.461, GPT-5.6-sol 0.874/0.534). This agreement is partly structural: each gold specification is derived from a feasible set of the user's later highly rated items, so compliant sets are drawn from a region of the pool enriched in those items. It is therefore not evidence that compliance causes preference alignment. Items absent from observed future behavior are unobserved, not known to be disliked. Many requests also ask to depart from past behavior: on Goodreads, 445 of 900 test requests require authors the reader has not read before, 625 require a minimum number of lesser-known titles, and 92 exclude the reader's most-read main genres; 804 contain at least one of these conditions (815 of 900 on Amazon). We have not measured user satisfaction or online behavior for compliant versus non-compliant sets.

{\setlength{\tabcolsep}{4.5pt}\begin{table*}[!t]
\centering
\caption{Constraint satisfaction on the complete 900-task test split. CSR: fraction of tasks whose returned set satisfies every predicate; violation rate: mean per-task fraction of returned items breaking an item-level predicate; R@10 and Jaccard: overlap with the reader's observed future items, for context only. CSR intervals are two-sided 95\% Wilson intervals over tasks.}
\label{tab:main}
\small
\begin{tabular*}{\textwidth}{@{\extracolsep{\fill}}lcccccc@{}}
\toprule
Agent & CSR & 95\% CI & Viol. rate & R@10 & Jaccard & Tokens/task \\
\midrule
Random from pool & 0.000 & [0.000, 0.004] & 0.740 & 0.076 & 0.044 & -- \\
Most popular & 0.001 & [0.000, 0.006] & 0.765 & 0.101 & 0.062 & -- \\
Item oracle + greedy cap & 0.200 & [0.175, 0.227] & 0.000 & 0.328 & 0.239 & -- \\
Qwen3-32B parser + solver & 0.704 & [0.674, 0.733] & 0.185 & 0.455 & 0.350 & 35,901 \\
Qwen3-32B end-to-end & 0.503 & [0.471, 0.536] & 0.168 & 0.375 & 0.277 & 82,880 \\
Qwen3-32B, gold specification given & 0.677 & [0.645, 0.706] & 0.092 & 0.424 & 0.315 & 34,569 \\
Gemma 4 31B parser + solver & 0.791 & [0.763, 0.816] & 0.164 & 0.476 & 0.372 & 39,389 \\
Gemma 4 31B end-to-end & 0.792 & [0.765, 0.817] & 0.064 & 0.461 & 0.349 & 90,183 \\
Gemma 4 31B, gold specification given & 0.976 & [0.963, 0.984] & 0.008 & 0.498 & 0.381 & 38,551 \\
GPT-4o-mini parser + solver & 0.569 & [0.536, 0.601] & 0.181 & 0.456 & 0.343 & 42,206 \\
GPT-4o-mini end-to-end & 0.258 & [0.230, 0.287] & 0.196 & 0.287 & 0.195 & 99,038 \\
GPT-4o-mini, gold specification given & 0.383 & [0.352, 0.416] & 0.069 & 0.345 & 0.244 & 62,414 \\
GPT-4o parser + solver & 0.753 & [0.724, 0.780] & 0.170 & 0.455 & 0.349 & 17,139 \\
GPT-4o end-to-end & 0.429 & [0.397, 0.461] & 0.077 & 0.352 & 0.246 & 83,328 \\
GPT-4o, gold specification given & 0.572 & [0.540, 0.604] & 0.004 & 0.413 & 0.295 & 59,243 \\
GPT-5.6-sol parser + solver & 0.812 & [0.785, 0.836] & 0.149 & 0.484 & 0.379 & 14,996 \\
GPT-5.6-sol end-to-end & 0.874 & [0.851, 0.895] & 0.025 & 0.534 & 0.417 & 50,137 \\
GPT-5.6-sol, gold specification given & 1.000 & [0.996, 1.000] & 0.000 & 0.556 & 0.438 & 32,140 \\
Gold specification + solver (oracle) & 1.000 & [0.996, 1.000] & 0.000 & 0.574 & 0.451 & -- \\
\bottomrule
\end{tabular*}
\end{table*}
}

\paragraph{Calibration of the gold-specification cell.}
The verifier becomes an exact test against gold in this cell, so we compare the
models with greedy repair and verifier-guided model-free search at nominal
12-step and larger budgets. The implemented short verify-and-repair loops
do not reproduce the strongest model's score; this does not exclude better
model-free search procedures.

\begin{table*}[!t]
\centering
\caption{Construction baselines with gold constraints. The item oracle ranks by popularity with a greedy author cap and no global planning. Budget counts repair rounds (greedy repair), swap proposals (local search), or model-response steps (LLMs); the units are not comparable. At 12 proposals local search reaches \CalibSearchMatched{}, versus \CsrSolGoldSpecLLM{} for the strongest model.}
\label{tab:calibration}
\small
\begin{tabular*}{\textwidth}{@{\extracolsep{\fill}}llccc@{}}
\toprule
Agent & Budget & CSR & \texttt{long\_tail} & \texttt{diversity} \\
\midrule
Item oracle + greedy cap & -- & 0.200 & 0.003 & 0.574 \\
Greedy + repair tool & 12 & 0.260 & 0.003 & 0.747 \\
Verifier-guided search & 12 & 0.268 & 0.174 & 0.856 \\
Verifier-guided search & 100 & 0.599 & 0.722 & 0.982 \\
Verifier-guided search & 500 & 0.840 & 0.901 & 1.000 \\
\addlinespace
Qwen3-32B & 12 & 0.677 & 0.771 & 0.776 \\
Gemma 4 31B & 12 & 0.976 & 0.984 & 0.985 \\
GPT-4o-mini & 12 & 0.383 & 0.379 & 0.553 \\
GPT-4o & 12 & 0.572 & 0.557 & 0.662 \\
GPT-5.6-sol & 12 & 1.000 & 1.000 & 1.000 \\
\addlinespace
Exact solver (oracle) & -- & 1.000 & 1.000 & 1.000 \\
\bottomrule
\end{tabular*}
\end{table*}

\paragraph{Efficiency.}
Solver-backed pipelines use fewer tokens for every model. For Qwen this saving
accompanies higher accuracy; for Gemma the scores are nearly equal. The saving
also accompanies higher accuracy for GPT-4o-mini and GPT-4o. GPT-5.6-sol is the
exception: its solver-backed run is cheaper but less accurate, which motivates
the paired intervention rather than an unconditional efficiency recommendation.

\section{Paired Solver Replay Details}
\label{app:handoff-details}

\begin{table*}[!t]
\centering
\caption{Same-specification solver replay. Each cached end-to-end specification is executed by CP-SAT, which sees only the specification and metadata, and compared with the model's original answer. $n_S/n_U$: safe and unsafe specifications, including infeasible ones; $\Delta_{\rm all}$: direct minus solver CSR over 900 tasks. Table~\ref{tab:handoff-tests} gives discordant counts and paired tests.}
\label{tab:solver-handoff}
\small
\begin{tabular*}{\textwidth}{@{\extracolsep{\fill}}llrccccc@{}}
\toprule
& & & \multicolumn{2}{c}{safe specification} & \multicolumn{2}{c}{Unsafe specification} & \\
\cmidrule(lr){4-5} \cmidrule(lr){6-7}
Model & Catalog & $n_S/n_U$ & Solver & Direct & Solver & Direct & $\Delta_{\rm all}$ \\
\midrule
Qwen3-32B & Books & 534/366 & 1.000 & 0.706 & 0.260 & 0.208 & -0.196 \\
Qwen3-32B & Products & 584/316 & 1.000 & 0.716 & 0.149 & 0.209 & -0.163 \\
Gemma 4 31B & Books & 638/262 & 1.000 & 0.989 & 0.210 & 0.313 & +0.022 \\
Gemma 4 31B & Products & 701/199 & 1.000 & 1.000 & 0.141 & 0.387 & +0.054 \\
GPT-4o-mini & Books & 304/596 & 1.000 & 0.398 & 0.337 & 0.186 & -0.303 \\
GPT-4o & Books & 590/310 & 1.000 & 0.554 & 0.287 & 0.190 & -0.326 \\
GPT-5.6-sol & Books & 699/201 & 1.000 & 1.000 & 0.179 & 0.438 & +0.058 \\
GPT-5.6-sol & Products & 727/173 & 1.000 & 1.000 & 0.092 & 0.422 & +0.063 \\
\bottomrule
\end{tabular*}
\end{table*}

The safe slice isolates removable construction loss. CP-SAT is perfect there
for every model by definition, while direct success ranges from
\HandoffMinicorrectDirect{} to \HandoffSolcorrectDirect{}. On the unsafe slice,
one solver execution is not a semantic guarantee: another feasible-set
objective could select a different admitted answer. The set-theoretic
conclusion is objective-independent: an unsafe interface is infeasible or admits a
gold-invalid set, so it cannot guarantee a request-valid answer.
Exact McNemar tests use direct-only and solver-only discordant task pairs.
\begin{table*}[!t]
\centering
\caption{Paired solver replay tests and infeasible predictions. Direct-only and solver-only count discordant outcomes on the same 900 cached specifications; $p$ is a two-sided exact McNemar test without multiplicity adjustment. The last two columns count infeasible specifications and gold-valid direct answers among them; solver success on them is zero.}
\label{tab:handoff-tests}
\scriptsize
\begin{tabular*}{\textwidth}{@{\extracolsep{\fill}}llrrcrr@{}}
\toprule
Model & Catalog & Direct-only & Solver-only & $p$ & Infeasible & Direct pass \\
\midrule
Qwen3-32B & Books & 34 & 210 & \texttt{3.79e-32} & 120 & 6 \\
Qwen3-32B & Products & 42 & 189 & \texttt{1.86e-23} & 158 & 16 \\
Gemma 4 31B & Books & 43 & 23 & \texttt{1.87e-2} & 115 & 17 \\
Gemma 4 31B & Products & 53 & 4 & \texttt{5.91e-12} & 123 & 23 \\
GPT-4o-mini & Books & 43 & 316 & \texttt{1.75e-52} & 36 & 0 \\
GPT-4o & Books & 26 & 319 & \texttt{2.76e-65} & 109 & 4 \\
GPT-5.6-sol & Books & 58 & 6 & \texttt{9.03e-12} & 112 & 27 \\
GPT-5.6-sol & Products & 58 & 1 & \texttt{2.08e-16} & 120 & 31 \\
\bottomrule
\end{tabular*}
\end{table*}

Table~\ref{tab:handoff-tests} also separates infeasible predictions from
other unsafe specifications. For GPT-5.6-sol on Goodreads, direct execution
succeeds on 27 of 112 infeasible predictions. Those successes contribute
27 of the net 52 tasks lost under solver replay; the remaining net loss
comes from satisfiable unsafe predictions. Paired tests are conditional on
these cached specifications and this solver selection policy.

\section{Replication and Construction Stress Tests}
\label{app:replication}

Products change taxonomy, vocabulary, item space, and available fields; in
particular, they have no publication-year predicate.
Table~\ref{tab:second-domain} reports the complete replication numbers behind
the right panel of Figure~\ref{fig:diagnosis}: the ordering of end-to-end CSR
and the absence of construction-attributed failure for GPT-5.6-sol reproduce.
Gemma has seven such failures on Goodreads and none on Amazon, and the same-specification table above shows that all three models with
paired replay on both catalogs retain their replay sign.

\begin{table*}[!t]
\centering
\caption{Failure attribution on books and on an independently built products catalog. CSR is end-to-end; $F_{\rm ground}$ and $F_{\rm construct}$ are shares of all tasks assigned to grounding and construction by the priority rule.}
\label{tab:second-domain}
\small
\begin{tabular*}{\textwidth}{@{\extracolsep{\fill}}lcccccc@{}}
\toprule
& \multicolumn{3}{c}{Books} & \multicolumn{3}{c}{Products} \\
\cmidrule(lr){2-4}\cmidrule(lr){5-7}
Model & CSR & $F_{\rm ground}$ & $F_{\rm construct}$ & CSR & $F_{\rm ground}$ & $F_{\rm construct}$ \\
\midrule
Qwen3-32B & 0.503 & 0.322 & 0.174 & 0.538 & 0.278 & 0.184 \\
Gemma 4 31B & 0.792 & 0.200 & 0.008 & 0.864 & 0.136 & 0.000 \\
GPT-4o-mini & 0.258 & 0.539 & 0.203 & 0.272 & 0.478 & 0.250 \\
GPT-4o & 0.429 & 0.279 & 0.292 & 0.523 & 0.206 & 0.271 \\
GPT-5.6-sol & 0.874 & 0.126 & 0.000 & 0.889 & 0.111 & 0.000 \\
\midrule
Rule parser $+$ solver & 0.766 & -- & -- & 0.850 & -- & -- \\
Feasibility oracle & 1.000 & -- & -- & 1.000 & -- & -- \\
\bottomrule
\end{tabular*}
\end{table*}

{\setlength{\tabcolsep}{4pt}\begin{table*}[!t]
\centering
\caption{Construction probes. Reference splits contain 900 tasks; each stress split contains \ProbeTasks{}. Density: median over 25 task files, each estimated from 20{,}000 random $k$-subsets of item-valid candidates. Search-500: local search with 500 swap proposals. Checks: mean verifier calls per task. The scarce-pool, enlarged-set, and numeric probes raise the completion cap from 4{,}000 to 8{,}000 tokens; verifier removal is tested only on the enlarged-pool split.}
\label{tab:probes}
\small
\begin{tabular*}{\textwidth}{@{\extracolsep{\fill}}llcccc@{}}
\toprule
Split & Construction pressure & Density & Search-500 & GPT-5.6-sol & Checks \\
\midrule
Main test split & $|C_u|=60$, $k\in[3,8]$ & 0.4082 & 0.840 & 1.000 & 1.01 \\
Products split & $|C_u|=60$ & 0.3452 & 0.917 & 1.000 & 1.00 \\
Scarce pool & $k=20$, $|C_u|=120$ & 0.0273 & 0.083 & 1.000 & 1.03 \\
Enlarged pool & $|C_u|=200$, $k\le 12$ & 0.0111 & 0.283 & 1.000 & 1.00 \\
Competing families & diversity $+$ long tail & 0.0059 & 0.467 & 1.000 & 1.02 \\
Enlarged set size & $k=25$, $|C_u|=250$ & 0.0015 & 0.050 & 1.000 & 1.07 \\
Numeric aggregate & count sum in $\pm2\%$ window & 0.0001 & 0.033 & 1.000 & 1.08 \\
\midrule
Verifier removed & enlarged pool; no verifier & 0.0111 & -- & 1.000 & 0.00 \\
\bottomrule
\end{tabular*}
\end{table*}
}

\begin{figure}[t]
\centering
\includegraphics[width=0.66\textwidth]{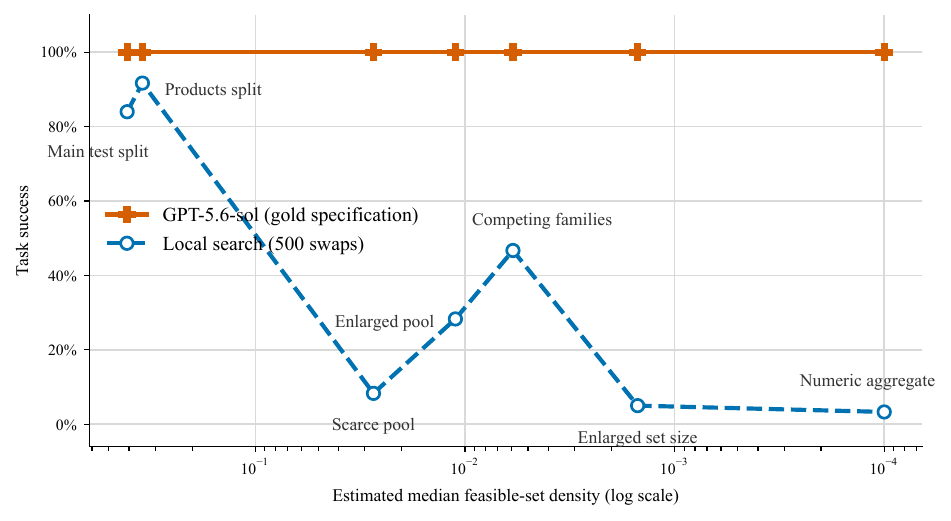}
\caption{Construction probes do not break observed saturation. Each stress split contains \ProbeTasks{} tasks; reference splits contain 900. Estimated median solution density spans about \ProbeDensityOrders{} orders of magnitude. Local search reaches \ProbeBudgetSearch{} on the numeric probe; GPT-5.6-sol solves every tested task. Budgets and density-estimation limits are described in this appendix.}
\label{fig:probes}
\end{figure}

Solution density estimates the fraction of sampled $k$-subsets of item-valid
candidates that satisfy all set-level conditions. The probes vary pool and set
size, scarcity, competing quotas, and a narrow numeric aggregate. Density is estimated on the first 25 task files in lexicographic order,
using 20{,}000 random subsets per task; these are descriptive subset estimates,
not whole-split measurements. At density 0.0001, only about two samples per
task succeed, so the lowest estimates are imprecise. Low density also does
not imply difficulty for a structured search algorithm. Search-500 is the
implemented local swap search, scored by the number of satisfied families;
its replacement pool includes item-invalid candidates. Its failure does not
exclude stronger model-free heuristics. The main test splits contain
900 tasks, whereas each stress split contains 60. The scarce-pool, enlarged-set,
and numeric probes raise the completion cap from 4{,}000 to 8{,}000 tokens;
the other probes and enlarged-pool verifier ablation retain 4{,}000.
The numeric constraint sums ratings counts, not rating scores. GPT-5.6-sol
solves all tested tasks under these budgets; verifier-call counts alone do
not measure total reasoning effort.

\section{Strict Grounding and Shared Misreads}
\label{app:strictness}

{\setlength{\tabcolsep}{5.4pt}\begin{table*}[!t]
\centering
\caption{Grounding under a strict test. Each predicted specification falls in exactly one class: equiv, $\mathcal{S}(\hat P)=\mathcal{S}(P)$; over, safe but excluding some gold-valid sets; unsat, over-restricted to infeasibility; perm, satisfiable but unsafe. The middle block reports observed CSR on the two over-restrictive classes. The right block recomputes the conditional construction rate of Table~\ref{tab:core-results} with equivalence instead of safety; since equivalence implies safety, this moves failures only from construction to grounding, by at most \StrictMaxShift{}.}
\label{tab:strictness}
\small
\begin{tabular*}{\textwidth}{@{\extracolsep{\fill}}llcccccccc@{}}
\toprule
& & \multicolumn{4}{c}{Specification class (share of tasks)} & \multicolumn{2}{c}{CSR on slice} & \multicolumn{2}{c}{$F_{\rm construct}$ given} \\
\cmidrule(lr){3-6} \cmidrule(lr){7-8} \cmidrule(lr){9-10}
Model & Catalog & equiv & over & unsat & perm & over & unsat & safe & equiv \\
\midrule
Qwen3-32B & Books & 0.531 & 0.062 & 0.133 & 0.273 & 0.661 & 0.050 & 0.294 & 0.289 \\
Gemma 4 31B & Books & 0.639 & 0.070 & 0.128 & 0.163 & 0.968 & 0.148 & 0.011 & 0.009 \\
GPT-4o-mini & Books & 0.302 & 0.036 & 0.040 & 0.622 & 0.312 & 0.000 & 0.602 & 0.592 \\
GPT-4o & Books & 0.511 & 0.144 & 0.121 & 0.223 & 0.631 & 0.037 & 0.446 & 0.467 \\
GPT-5.6-sol & Books & 0.706 & 0.071 & 0.124 & 0.099 & 1.000 & 0.241 & 0.000 & 0.000 \\
\midrule
Qwen3-32B & Products & 0.543 & 0.106 & 0.176 & 0.176 & 0.705 & 0.101 & 0.284 & 0.282 \\
Gemma 4 31B & Products & 0.678 & 0.101 & 0.137 & 0.084 & 1.000 & 0.187 & 0.000 & 0.000 \\
GPT-4o-mini & Products & 0.401 & 0.013 & 0.027 & 0.559 & 0.500 & 0.000 & 0.603 & 0.607 \\
GPT-4o & Products & 0.596 & 0.116 & 0.114 & 0.174 & 0.654 & 0.175 & 0.381 & 0.388 \\
GPT-5.6-sol & Products & 0.708 & 0.100 & 0.133 & 0.059 & 1.000 & 0.258 & 0.000 & 0.000 \\
\bottomrule
\end{tabular*}
\end{table*}
}

Safety admits satisfiable over-restriction; equivalence rejects it. The
strict criterion can only move failures from construction to grounding because
equivalence implies safety. Across the ten model--catalog pairs it changes
conditional construction failure by at most \StrictMaxShift{} and leaves every
zero unchanged. Over-restriction that makes the specification infeasible is
already classified as unsafe; the residual safe-but-incomplete class retains at least one gold-valid
answer but may exclude others.

\paragraph{Consensus-misread screen.}
No model writes a safe specification on \AmbigAllUncorrect{} books tasks.
Requiring at least \AmbigThreshold{} models to be refuted by the same predicate
leaves \AmbigConsensus{} tasks, versus a conditioned null mean of
\AmbigNullMean{} with interval $[\AmbigNullLo{},\AmbigNullHi{}]$. Products
leave \AmbigAmzConsensus{} candidates. The null preserves which models name a
counterexample and restricts draws to each task's active predicates; models
with unsatisfiable specifications cast no predicate vote. The resulting
counts summarize shared predicate-level failures across models.

\section{Additional Failure Diagnostics}
\label{app:diagnostics}

\paragraph{Evidence trace.}
{\setlength{\tabcolsep}{3pt}\begin{table*}[!t]
\centering
\caption{Complementary evidence measurements. Source reached: coverage of required source categories; entities resolved: history-item metadata coverage; operationalized: fraction of derivable gold facts written into history-derived list predicates; Specification safe: task-level safety rate. Denominators differ and retrieval covers the full rollout, so column differences are not stage losses. Rule-parser specifications are outside the semantic-check runs.}
\label{tab:evidence}
\small
\begin{tabular*}{\textwidth}{@{\extracolsep{\fill}}lcccc@{}}
\toprule
Agent & Source reached & Entities resolved & Operationalized & Specification safe \\
\midrule
Qwen3-32B parser + solver & 0.750 & 0.564 & 0.786 & 0.607 \\
Qwen3-32B end-to-end & 0.949 & 0.587 & 0.701 & 0.593 \\
Gemma 4 31B parser + solver & 0.811 & 0.697 & 0.889 & 0.718 \\
Gemma 4 31B end-to-end & 1.000 & 0.706 & 0.874 & 0.709 \\
GPT-4o-mini parser + solver & 0.948 & 0.735 & 0.456 & 0.327 \\
GPT-4o-mini end-to-end & 0.992 & 0.736 & 0.467 & 0.338 \\
GPT-4o parser + solver & 1.000 & 0.917 & 0.760 & 0.636 \\
GPT-4o end-to-end & 1.000 & 0.918 & 0.757 & 0.656 \\
GPT-5.6-sol parser + solver & 0.858 & 0.779 & 0.950 & 0.781 \\
GPT-5.6-sol end-to-end & 1.000 & 0.941 & 0.951 & 0.777 \\
\bottomrule
\end{tabular*}
\end{table*}
}

Source coverage is generally high in end-to-end runs, but the history metadata
and operationalization measurements are incomplete. Columns average different
quantities and cannot be subtracted to obtain losses along a common funnel.
Coverage is measured over the entire trajectory, so operationalization may
condition on facts retrieved only after the parser submitted its object.
Pre-submission trace snapshots would be required to identify facts available
to the parser at the time it formed the specification.

\paragraph{Predicate attribution.}
\begin{table*}[!t]
\centering
\caption{Not every wrong predicate costs a task. Sufficient: share of tasks lost by injecting the agent's value into an otherwise safe specification; necessary: share of lost tasks won back by restoring this predicate alone. Predicates wrong on fewer than 5 tasks are omitted; brackets are Wilson intervals.}
\label{tab:attribution}
\small
\begin{tabular*}{\textwidth}{@{\extracolsep{\fill}}llrcc@{}}
\toprule
Predicate & Family & Wrong & Sufficient & Necessary \\
\midrule
\texttt{include\_genres} & preference & 283 & 0.28 [0.23, 0.34] & 0.52 [0.43, 0.62] \\
\texttt{exclude\_genres} & preference & 321 & 0.20 [0.16, 0.25] & 0.23 [0.16, 0.31] \\
\texttt{exclude\_read\_authors} & cross\_source & 362 & 0.12 [0.09, 0.16] & 0.35 [0.26, 0.44] \\
\texttt{include\_shelves} & interest & 131 & 0.24 [0.18, 0.32] & 0.46 [0.32, 0.61] \\
\texttt{exclude\_history\_genres} & cross\_source & 69 & 0.36 [0.26, 0.48] & 0.18 [0.09, 0.33] \\
\texttt{require\_history\_shelves} & cross\_source & 94 & 0.17 [0.11, 0.26] & 0.30 [0.17, 0.47] \\
\texttt{exclude\_read\_items} & temporal & 73 & 0.08 [0.04, 0.17] & 0.38 [0.25, 0.54] \\
\texttt{genre\_composition} & count & 8 & 0.75 [0.41, 0.93] & 0.33 [0.10, 0.70] \\
\texttt{min\_publication\_year} & temporal & 5 & 1.00 [0.57, 1.00] & 0.60 [0.23, 0.88] \\
\texttt{keyword} & keyword & 20 & 0.20 [0.08, 0.42] & 0.17 [0.05, 0.45] \\
\texttt{exclude\_shelves} & interest & 150 & 0.02 [0.01, 0.06] & 0.11 [0.04, 0.24] \\
\texttt{max\_per\_genre} & diversity & 20 & 0.05 [0.01, 0.24] & 0.20 [0.04, 0.62] \\
\texttt{min\_new\_authors} & cross\_source & 52 & 0.00 [0.00, 0.07] & 0.00 [0.00, 0.24] \\
\bottomrule
\end{tabular*}
\end{table*}

A frequent mismatch need not be a costly one. Replacing one gold predicate
with the agent's value measures whether the error is sufficient to lose a task;
restoring one predicate in the agent's object measures whether the repair is
enough to recover an observed loss. These solver-conditional interventions rank
engineering priorities rather than certify specifications.

\paragraph{Constraint families.}
\begin{table*}[!t]
\centering
\caption{Per-family satisfaction. A family is satisfied when all of its predicates hold, so one task can fail in several columns. The gold-specification columns isolate families the agent cannot satisfy even when told what to satisfy. No family is active in fewer than 30 test tasks.}
\label{tab:families}
\small
\resizebox{\textwidth}{!}{%
\begin{tabular}{lrcccccccccc}
\toprule
& & & \multicolumn{2}{c}{Qwen3-32B} & \multicolumn{2}{c}{Gemma 4 31B} & \multicolumn{3}{c}{GPT-4o} & \multicolumn{2}{c}{GPT-5.6-sol} \\
\cmidrule(lr){4-5} \cmidrule(lr){6-7} \cmidrule(lr){8-10} \cmidrule(lr){11-12}
Family & Tasks & Rule & Pred+Solver & Gold+LLM & Pred+Solver & Gold+LLM & Pred+Solver & End-to-end & Gold+LLM & End-to-end & Gold+LLM \\
\midrule
\texttt{preference} & 900 & 0.960 & 0.952 & 0.884 & 0.954 & 0.990 & 0.958 & 0.918 & 0.994 & 0.974 & 1.000 \\
\texttt{temporal} & 900 & 0.838 & 0.936 & 0.893 & 0.974 & 0.991 & 0.973 & 0.944 & 0.994 & 0.990 & 1.000 \\
\texttt{count} & 900 & 0.982 & 0.873 & 0.990 & 0.878 & 0.999 & 0.861 & 0.970 & 0.977 & 0.996 & 1.000 \\
\texttt{long\_tail} & 625 & 0.978 & 0.850 & 0.771 & 0.853 & 0.984 & 0.837 & 0.510 & 0.557 & 0.936 & 1.000 \\
\texttt{cross\_source} & 584 & 0.959 & 0.866 & 0.918 & 0.959 & 0.985 & 0.920 & 0.848 & 0.995 & 0.962 & 1.000 \\
\texttt{keyword} & 524 & 1.000 & 0.979 & 0.866 & 0.966 & 0.996 & 0.998 & 0.964 & 0.996 & 0.996 & 1.000 \\
\texttt{diversity} & 340 & 0.997 & 0.850 & 0.776 & 0.862 & 0.985 & 0.865 & 0.624 & 0.662 & 0.935 & 1.000 \\
\texttt{interest} & 290 & 1.000 & 0.893 & 0.903 & 0.876 & 0.993 & 0.931 & 0.886 & 0.993 & 0.917 & 1.000 \\
\bottomrule
\end{tabular}
}
\end{table*}

Cross-source deficits primarily shrink when gold grounding is supplied, while
long-tail and diversity deficits persist for weaker constructors. Qwen versus
Gemma demonstrates that construction reliability can differ sharply at the
same scale, and GPT-5.6-sol eliminates the latter deficits from gold.

\paragraph{Specification complexity.}
\begin{figure*}[t]
\centering
\includegraphics[width=\textwidth]{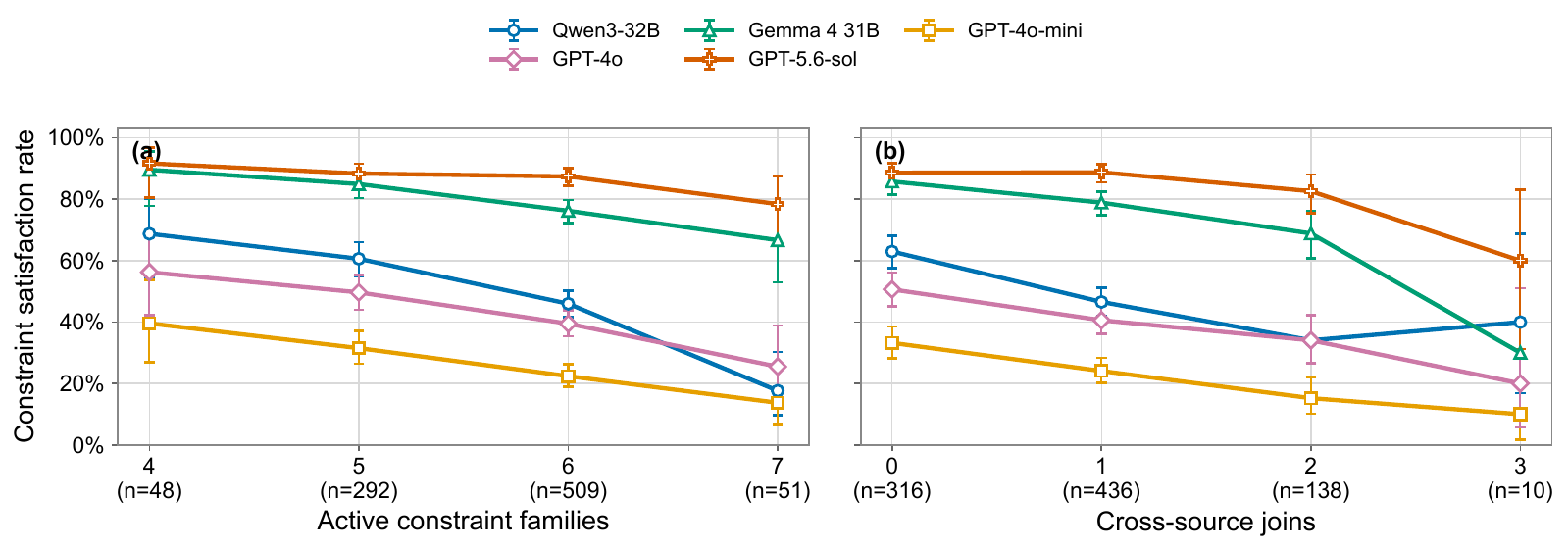}
\caption{Satisfaction against the number of constraint families combined (left) and the number of cross-source joins required (right). Curves report end-to-end CSR for all five evaluated models; error bars are 95\% Wilson intervals and slices with fewer than ten tasks are omitted. The intervals quantify task sampling, not rollout variance. Every task is certified feasible, so the plot describes an association with task composition rather than a causal effect of complexity.}
\label{fig:scaling}
\end{figure*}

Higher family counts are generally associated with lower CSR across models.
More history--catalog joins show the same broad pattern, although the
three-join slice contains only ten tasks and should not support a monotonicity
claim. Because bucket composition changes with the horizontal axis, these
curves diagnose where performance is weakest; they do not estimate a causal
effect of adding one constraint or join.

\section{Model-Visible Conventions and Target-Genre Derivation}
\label{app:conventions}

This appendix documents how each derived value is communicated to the model,
reports one convention that the model-visible instructions do not determine,
and separates the results that depend on it from those that do not. All
numbers come from the task files and the cached rollouts of the reported runs;
no model was run again.

\paragraph{Request modes.}
Requests are generated from their specifications, and each condition is
rendered either literally, as a paraphrase whose value can be read from the
request, or as a derivation rule whose value must be computed from the
user's history. On Goodreads, 279 of 900 test requests do not name the target
genre, 455 contain at least one condition whose value must be derived, and 711
contain at least one condition that is not stated literally. The corresponding
Amazon counts are 264, 425, and 562. The test splits instantiate 15 predicate
types in eight families, with four to seven families combined per request:
item attributes (genre, tag, keyword, publication year), history-dependent
conditions (consumed items, previously read authors, new-author minimums,
most-read genres, most-used tags), and constraints on the returned set (size,
per-author and per-genre caps, genre coverage, long-tail quotas). This breadth
supports evaluation of constraint composition within the generation protocol.
It does not establish generalization to independently authored requests,
which has not been tested; all results are specific to the generation
templates and their conventions.

\paragraph{One complete task.}
The request of Goodreads test task 13 reads, in full:

\begin{quote}
\small
You help a returning reader find their next books. Use the available tools to
inspect the reader's history and the candidate books before deciding.
Recommend more books in the single genre this reader reads most often. Rank
the reader's history by each book's main genre, set aside the genre you are
recommending, and rule out picks whose main genre falls in the top 2 of what
remains. Allow no more than 2 books from any single author. Every book must
carry the catalog tag `picture-book'. Include at least 2 lesser-known books
--- titles with no more than 83 ratings. Return exactly 8 books. Don't
recommend books that are already in the reader's history. Only include books
published in or after 2005. Skip netgalley titles entirely. Output only the
chosen book ids as a set.
\end{quote}

The accessible evidence consists of the reader's 100 pre-cutoff interactions
(item identifier, rating, and date); item metadata in pages of ten (title,
authors, year, primary genre, and the first eight entries of the genre-tag
and shelf lists); a summary of the 60-item candidate pool; search and
filtering over that pool; and a checker that evaluates a proposed set against
the agent's own working specification. The gold specification requires eight
items, at most two per author, publication year at least 2005, exclusion of
the read items, the genre \texttt{picture-books}, exclusion of the genre
\texttt{netgalley}, the tag \texttt{picture-book}, exclusion of the main genres
\texttt{poetry} and \texttt{childrens}, and at least two items with no more
than 83 ratings.

\paragraph{Definitions available to the model.}
Figure~\ref{fig:overview} abbreviates the request. In the actual requests the
explored-genres condition either lists the genres or states the rule, as in
the third sentence above: count history items by main genre, set aside the
requested genre, and exclude the top $N$ of the rest. The parser's system
prompt repeats this rule and the metadata tool returns the primary-genre field
it refers to. Thresholds such as ``lesser-known'' and ``recent'' are stated
numerically in the request.

\paragraph{A convention the model-visible instructions do not determine.}
The phrase ``the single genre this reader reads most often'' is resolved by
the generator as the most frequent tag when every catalog genre tag of every
history item is counted. Counting each item's primary genre is an equally
reasonable reading, and neither the request nor the system prompt states which
is intended. On Goodreads the generator also counts up to twenty tags per
item, whereas the metadata tool returns eight. On Amazon the generator counts
every level of an item's category path except the top level, which is likewise
not stated. The recoverability check of Section~\ref{sec:benchmark} recomputes
values from the full frozen metadata and therefore did not detect either
issue.

This affects the tasks whose target genre must be derived: 279 on Goodreads
and 264 on Amazon. In the cached GPT-5.6-sol end-to-end specifications, the
written genre equals the gold value on 68 of 279 Goodreads tasks and on 1 of
264 Amazon tasks, and equals the user's most frequent primary genre on 258 and
227 tasks, respectively. On Goodreads, applying the generator's rule to the
tags the tool returns fails to reproduce the gold value on 74 of the 279
tasks. Disagreement with gold on these tasks therefore cannot, by itself,
establish a grounding error by the model. The safety and equivalence checks
remain valid with respect to the encoded gold specifications, but their
reading as measures of language grounding is qualified on this subset.

\paragraph{Results by whether the target genre is named.}
Table~\ref{tab:named-derived} splits the end-to-end results of
Table~\ref{tab:core-results} and Table~\ref{tab:second-domain} accordingly.
The named-genre rows are unaffected by the convention. The ordering of models
by end-to-end CSR on the named-genre Goodreads tasks is the same as on the
full split, and specification safety and final-answer success remain distinct
measurements. The split is descriptive: the two groups contain different
tasks, and we do not claim that the failure decomposition is invariant to it
or that every remaining predicate has been audited. The gold-specification
construction results, including the comparison of Qwen3-32B with Gemma 4 31B,
and the construction stress splits bypass target-genre derivation and do not
depend on the convention.

\begin{table}[t]
\centering
\small
\caption{End-to-end results by whether the request names the target genre
or requires deriving it from history. Named: 621 Goodreads and 636 Amazon
test tasks; derived: 279 and 264. Safe and Equiv are rates of the end-to-end
specification; CSR is end-to-end. Derived-genre rows are subject to the
counting convention described in this appendix.}
\label{tab:named-derived}
\begin{tabular*}{\textwidth}{@{\extracolsep{\fill}}llcccccc@{}}
\toprule
& & \multicolumn{3}{c}{Genre named} & \multicolumn{3}{c}{Genre derived} \\
\cmidrule(lr){3-5} \cmidrule(lr){6-8}
Model & Catalog & Safe & Equiv & CSR & Safe & Equiv & CSR \\
\midrule
Qwen3-32B & Books & 0.688 & 0.647 & 0.580 & 0.384 & 0.272 & 0.333 \\
Gemma 4 31B & Books & 0.805 & 0.779 & 0.884 & 0.495 & 0.326 & 0.588 \\
GPT-4o-mini & Books & 0.353 & 0.335 & 0.269 & 0.305 & 0.229 & 0.233 \\
GPT-4o & Books & 0.718 & 0.583 & 0.459 & 0.516 & 0.351 & 0.362 \\
GPT-5.6-sol & Books & 0.878 & 0.857 & 0.961 & 0.552 & 0.369 & 0.681 \\
\midrule
Qwen3-32B & Products & 0.766 & 0.725 & 0.623 & 0.367 & 0.106 & 0.333 \\
Gemma 4 31B & Products & 0.910 & 0.909 & 0.989 & 0.462 & 0.121 & 0.564 \\
GPT-4o-mini & Products & 0.511 & 0.503 & 0.325 & 0.182 & 0.155 & 0.144 \\
GPT-4o & Products & 0.863 & 0.756 & 0.597 & 0.345 & 0.208 & 0.345 \\
GPT-5.6-sol & Products & 0.956 & 0.956 & 1.000 & 0.451 & 0.110 & 0.621 \\
\bottomrule
\end{tabular*}
\end{table}

\paragraph{Rule parser.}
The rule parser reported in Table~\ref{tab:second-domain} is template-aware.
Its regular expressions are written against the phrasing bank used to
generate requests, it resolves history-derived values by calling the tools,
and it implements the generator's conventions, including the target-genre
counting rule over untruncated metadata. Its CSR therefore describes a
reference with template knowledge and different metadata access, and should
not be read as a comparison of language understanding under identical
information access. The prompts and tool schemas of the language-model agents
were developed on the 100-task development split; the parser's system prompt
contains routing rules that quote request phrasings.

\paragraph{Shared misreads.}
Of the 27 Goodreads consensus-misread tasks of
Appendix~\ref{app:strictness}, 20 are refuted on the target-genre predicate.
Twelve of these are derived-genre tasks, consistent with the convention above.
The other eight name the genre explicitly, so the convention cannot explain
them, and their cause has not been determined. An independent human audit of
these cases has not been completed.

\paragraph{Outputs under infeasible specifications.}
Table~\ref{tab:infeasible-trace} characterizes the end-to-end tasks whose
written specification is infeasible, for the three models whose proposal logs
are available. An infeasible specification cannot pass the agent's own
checker, so every gold-valid final set on these tasks was submitted against a
failing report. For GPT-5.6-sol, most such sets satisfy every predicate of the
written specification except the genre predicate. This describes how the
output departs from the specification. It does not establish whether the other
predicates were retained from the specification or derived again from the
request, because a gold-valid set satisfies a correctly written predicate in
either case; the control that removes the predicted specification while
keeping the request, tools, and budget has not been run. The infeasible
specifications are also concentrated on derived-genre tasks, so gold-valid
outputs in these cases should not be read as the model correcting a
misunderstanding of the request. We use ``recovery'' only operationally: the
model constructor returns a gold-valid set where exact execution of the
written specification cannot.

\begin{table}[t]
\centering
\small
\caption{End-to-end tasks with an infeasible written specification.
Derived: those on derived-genre tasks. Gold-valid: final set satisfies the
gold specification. Genre only: gold-valid sets that violate the genre
predicate of the written specification and no other.}
\label{tab:infeasible-trace}
\begin{tabular*}{\textwidth}{@{\extracolsep{\fill}}llrrrr@{}}
\toprule
Model & Catalog & Infeasible & Derived & Gold-valid & Genre only \\
\midrule
GPT-4o-mini & Books & 36 & 19 & 0 & 0 \\
GPT-4o & Books & 109 & 62 & 4 & 1 \\
GPT-5.6-sol & Books & 112 & 107 & 27 & 23 \\
\midrule
GPT-4o-mini & Products & 24 & 20 & 0 & 0 \\
GPT-4o & Products & 103 & 60 & 18 & 0 \\
GPT-5.6-sol & Products & 120 & 120 & 31 & 29 \\
\bottomrule
\end{tabular*}
\end{table}

\paragraph{Paired replay on named-genre tasks.}
To test whether the replay findings depend on the affected tasks,
Table~\ref{tab:named-replay} restricts the paired replay of
Table~\ref{tab:solver-handoff} to the tasks that name the target genre, which
do not involve the undisclosed counting rule. The estimated direction of the
replay effect matches the full split in all eight model--catalog pairs. Exact
replay improves CSR for Qwen3-32B, GPT-4o, and GPT-4o-mini, and lowers it for
GPT-5.6-sol on both catalogs and for Gemma 4 31B on Amazon; the smaller
difference for Gemma 4 31B on Goodreads is not statistically significant on
this subset. GPT-5.6-sol returns a valid set where exact execution of its own
specification does not on 29 named-genre Goodreads tasks and 16 named-genre
Amazon tasks, against 2 and 0 in the other direction. On named-genre Goodreads
tasks, all GPT-5.6-sol failures occur with unsafe specifications; on
named-genre Amazon tasks it makes no observed errors. These results show that
the target-genre counting issue is not the sole explanation for the observed
replay differences. They do not independently validate the remaining task
semantics or establish the mechanism of recovery, and they remain conditional
on the solver's selection policy.

\paragraph{Specification sufficiency and specification-dependent performance.}
Two existing results bear on the role of the written specification. First, a
safe written specification is sufficient for exact construction even when the
model constructor fails: on the named-genre Goodreads tasks with a safe
specification, exact replay returns a valid set on every task, whereas the
model constructor succeeds on 0.721 of them for Qwen3-32B, 0.549 for GPT-4o,
and 0.420 for GPT-4o-mini. These are avoidable construction failures under
sufficient written specifications. Second, the construction stage of the
gold-specification cell differs from the end-to-end setting only in the
specification it receives; the system prompt, request, tools, and budget are
the same. Replacing the model's own specification with the gold one raises CSR
from \CsrQwenEndToEnd{} to \CsrQwenGoldSpecLLM{} for Qwen3-32B,
\CsrGemmaEndToEnd{} to \CsrGemmaGoldSpecLLM{} for Gemma 4 31B,
\CsrMiniEndToEnd{} to \CsrMiniGoldSpecLLM{} for GPT-4o-mini, \CsrEndToEnd{} to
\CsrGoldSpecLLM{} for GPT-4o, and \CsrSolEndToEnd{} to \CsrSolGoldSpecLLM{} for
GPT-5.6-sol. Construction performance is therefore sensitive to the supplied
specification, including through the checker, whose feedback depends on that
specification. Neither result establishes whether, in the recovery cases, the
model corrects its predicted specification or reconstructs the answer from the
request, and neither measures performance without the specification, which
the no-specification control would address.

\begin{table}[t]
\centering
\small
\caption{Paired solver replay restricted to named-genre tasks (621 on
Goodreads, 636 on Amazon). Model and Replay: CSR of the model constructor and
of CP-SAT on the same cached specification. $\Delta$: model minus replay, on
this subset and on the full split. Discordant: tasks where only the model or
only the solver succeeds. $p$: two-sided exact McNemar test, unadjusted for
multiple comparisons.}
\label{tab:named-replay}
\begin{tabular*}{\textwidth}{@{\extracolsep{\fill}}llcccccc@{}}
\toprule
Model & Catalog & Model & Replay & $\Delta_{\rm named}$ & $\Delta_{\rm all}$ & Discordant & $p$ \\
\midrule
GPT-5.6-sol & Books & 0.961 & 0.918 & $+0.043$ & $+0.058$ & 29 / 2 & $4.6\times10^{-7}$ \\
GPT-5.6-sol & Products & 1.000 & 0.975 & $+0.025$ & $+0.063$ & 16 / 0 & $3.1\times10^{-5}$ \\
Gemma 4 31B & Books & 0.884 & 0.873 & $+0.011$ & $+0.022$ & 22 / 15 & 0.324 \\
Gemma 4 31B & Products & 0.989 & 0.947 & $+0.042$ & $+0.054$ & 29 / 2 & $4.6\times10^{-7}$ \\
Qwen3-32B & Books & 0.580 & 0.797 & $-0.217$ & $-0.196$ & 22 / 157 & $2.6\times10^{-26}$ \\
Qwen3-32B & Products & 0.623 & 0.822 & $-0.200$ & $-0.163$ & 28 / 155 & $1.6\times10^{-22}$ \\
GPT-4o & Books & 0.459 & 0.812 & $-0.353$ & $-0.326$ & 16 / 235 & $4.3\times10^{-51}$ \\
GPT-4o-mini & Books & 0.269 & 0.567 & $-0.298$ & $-0.303$ & 29 / 214 & $4.9\times10^{-36}$ \\
\bottomrule
\end{tabular*}
\end{table}

\end{document}